\documentclass[aps,prl,reprint,groupedaddress,amsmath,amssymb,nofootinbib,nobibnotes,floatfix]{revtex4-2}
\ifdefined\pdfgentounicode\IfFileExists{glyphtounicode.tex}{\input{glyphtounicode}\pdfgentounicode=1}{}\fi
\usepackage{graphicx}
\ifdefined\XeTeXversion
\DeclareFontShape{OMX}{cmex}{m}{n}{<->cmex10}{}
\DeclareFontFamily{U}{msa}{}
\DeclareFontShape{U}{msa}{m}{n}{<->msam10}{}
\DeclareMathSizes{10}{10}{7}{6}
\DeclareMathSizes{9}{9}{6}{6}
\DeclareMathSizes{8}{8}{6}{6}
\DeclareFontShape{TU}{lmr}{m}{it}{<->\UnicodeFontFile{lmroman10-italic}{\UnicodeFontTeXLigatures}}{}
\fi
\usepackage{xcolor}
\definecolor{navy}{RGB}{48,88,138}
\usepackage[colorlinks=true,allcolors=navy,bookmarksnumbered=true]{hyperref}
\newcommand{\lat}{\textit{Fermi}}
\newcommand{\etal}{\textit{et al.}}
\newcommand{\hd}{\mathrm{HD}}

\newcommand{\Myr}{\mathrm{yr}^{-1}}
\newcommand{\dd}{\mathrm{d}}

\hypersetup{pdftitle={Limits on Detecting Hellings-Downs Correlations with Gamma-Ray Pulsars},pdfauthor={Jianli Zhang, Yunlong Zhang, Ran Duan}}
\begin{document}
\title{Limits on Detecting Hellings--Downs Correlations with Gamma-Ray Pulsars}
\author{Jianli Zhang}
\email[Contact author: ]{jlzhang@bao.ac.cn}
\author{Yunlong Zhang}
\email[Contact author: ]{zhangyunlong@bao.ac.cn}
\author{Ran Duan}
\email[Contact author: ]{duanran@bao.ac.cn}
\affiliation{National Astronomical Observatories, Chinese Academy of Sciences, Beijing 100101, People's Republic of China}
\begin{abstract}
Can gamma rays reveal Hellings--Downs correlations? Timing 24 pulsars with \lat{} for 18.1 yr sets a 95\% credible upper limit on strain $A<3.53\times10^{-15}$ at $1\,\Myr$ for $h_c\propto f^{-2/3}$ and $\log_{10}A$ uniform on $[-20,-10]$. We simulate an isotropic Gaussian gravitational-wave background on the first 12 harmonics at $A=3.1\times10^{-15}$, the upper end of the NANOGrav 15 yr 90\% interval. With known timing, a quadratic test finds the pattern in 19.47\% of trials and gives 5\% false alarms for independent signals of equal power. At this rate, no phase test exceeds 30.85\% power.
\end{abstract}
\maketitle

\textit{Introduction}---A single pulsar can constrain the strength of a gravitational-wave background. Along one line of sight, however, slow changes in the pulse arrival times can also arise from irregularities in the pulsar's rotation. An isotropic background has a distinctive signature across the sky. The correlation between the timing residuals of two pulsars depends on their angular separation~\cite{HD}. Radio pulsar timing arrays have reported evidence for this Hellings--Downs (HD) pattern~\cite{NG,EPTA,PPTA,Meer,CPTA}.

Gamma rays provide an independent test because interstellar dispersion has a negligible effect on their arrival times~\cite{LAT}. The first 12.5 yr of \lat{} observations constrained the characteristic strain $A$ at $1\,\Myr$ to about $10^{-14}$~\cite{LAT,Val}. Using 17.6 yr of data, Xia \etal{} obtained an upper limit of $3.72\times10^{-15}$~\cite{Xia}, close to the strain inferred from radio timing.

\begin{figure*}[t]
\centering\includegraphics[width=.985\textwidth]{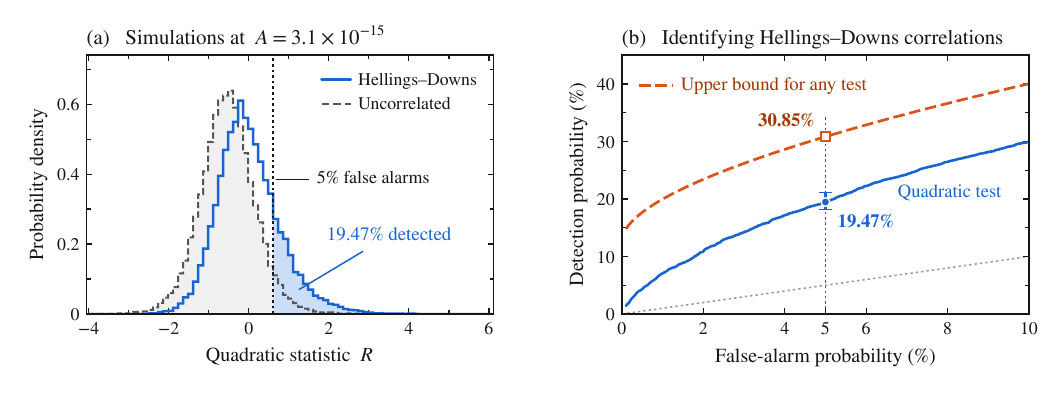}
\caption{\label{fig:power}How often can the 24 pulsars reveal Hellings--Downs correlations? Both panels use the same 12 frequencies, $A=3.1\times10^{-15}$, and known timing. (a) Simulations of the quadratic statistic $R$ for HD correlations (blue) and independent fluctuations with the same spectrum (gray). We choose $R=0.6093$ for a nominal 5\% false-alarm probability. The shaded blue tail contains 3894 of the 20\,000 HD realizations. (b) Varying the threshold gives the blue curve. Equation~(\ref{eq:binary}) gives the orange dashed bound for every test of the same phases. The error bar includes threshold uncertainty in the 95\% Monte Carlo interval. The gray diagonal gives the power of a random decision.}
\end{figure*}

The precision of a reconstructed HD curve depends on pulsar positions and on the frequencies at which the signal dominates the noise~\cite{AR}. A more basic task is to establish whether the angular correlations are present at all. We derive an upper bound on the detection probability of \emph{any} test of the photon phases. By comparing this bound with the power achieved by a quadratic statistic, we can limit the gain possible with a better method (Fig.~\ref{fig:power}).

\textit{Photon timing}---We use 1,031,054 photons recorded by the \lat{} Large Area Telescope (LAT) between barycentric modified Julian dates 54766 and 61380. To the 21 pulsars in the 122-day analysis of Xia \etal{}~\cite{Xia} we add three whose timing solutions we checked on held-out LAT photons~\cite{SM}. We hold the sample, observing times, photon weights, and pulse profiles fixed~\cite{Catalog,LATdata,LATrelease,Kerr,SM}. All results are conditional on this selection and these fitted profiles.

We measure each photon's arrival time relative to the pulsar's rotation. If the probability that photon $i$ comes from pulsar $p$ is $w_i$, its phase $\phi_i$ follows a mixture of the pulse profile $f_p$ and a uniform background. A delay $r_p(t_i)$ at the photon time $t_i$ shifts the phase by $\nu_p r_p(t_i)$ cycles, where $\nu_p$ is the spin frequency. Thus~\cite{Val,Clark}
\begin{align}
 p_i(x)&=1-w_i+w_i f_p(x),\quad \int_0^1 f_p(x)\,\dd x=1,\\
 \mathcal L&=\prod_p\prod_{i\in p}p_i\big[\phi_i-\nu_p r_p(t_i)\big].
 \label{eq:product}
\end{align}
All phases are taken modulo one. We evaluate the slowly varying delay at each photon time. Photons from one pulsar in the same 122-day epoch also share a Gaussian timing offset of rms $Q_p$. To infer the strain, we integrate over these shifts in 1310 epochs, the timing parameters, intrinsic red noise, and Solar System ephemeris uncertainties~\cite{PINT,DE440,BE,SM}. We use external constraints for J1231$-$1411 and a radio prior on the orbit of J1959$+$2048~\cite{SM}.

\textit{Isolating the angular correlations}---We compare HD with common uncorrelated red noise (CURN). Both predict the same spectrum of fluctuations in any one pulsar. Only HD correlates different pulsars. Even a perfect measurement of a single pulsar would therefore leave the two models indistinguishable.

For $h_c(f)=A(f/f_{\rm yr})^{-2/3}$ and $f_{\rm yr}=1\,\Myr$, the one-sided power spectrum of the timing residuals is
\begin{equation}
 S_r(f)=\frac{A^2}{12\pi^2 f_{\rm yr}^3}
 \left(\frac{f}{f_{\rm yr}}\right)^{-13/3}.
\end{equation}
We represent the delays by independent sine and cosine components at $f_k=k/T$, $k=1,\ldots,12$, over $T=18.11$ yr. Each component has covariance $\Gamma S_r(f_k)/T$ across pulsars. Both models have unit diagonal in $\Gamma$, including the pulsar term. For two distinct pulsars separated by $\theta_{pq}$, the HD model gives~\cite{HD}
\begin{equation}
 \Gamma_{pq}=\tfrac12+\tfrac32 x\ln x-\tfrac14 x,
 \qquad x=(1-\cos\theta_{pq})/2 .
\end{equation}
CURN sets these off-diagonal elements to zero.

Our 12 frequencies span 1.75--21 nHz. The strain quoted at 31.7 nHz follows by extrapolating the assumed power law. We use $a=A/10^{-15}$ below.

For this spectrum the original NANOGrav 15 yr analysis gave a median $a=2.4$ and a central 90\% credible interval $[1.8,3.1]$~\cite{NG}. Revised models of frequency-dependent radio noise give $2.1$ and $[1.6,2.7]$~\cite{CNM}. We start at the upper end of the original interval, $a=3.1$.

\textit{An ideal experiment}---Suppose we know the amplitude and all delays unrelated to the background. We take these delays to be independent of the background with the same distribution under both hypotheses. A test can always ignore this information. Any upper bound on power in this ideal experiment thus applies also when the timing parameters must be fitted~\cite{Romano,Robust,Summary}.

Figure~\ref{fig:power}(a) illustrates the difficulty even in this ideal experiment. After removing the known delays, we measure each photon's response to a small phase shift by $-p'_i(\phi_i)/p_i(\phi_i)$. We combine these responses in a quadratic statistic $R$ that gives more weight to fluctuations consistent with the HD pattern~\cite{Scores,SM}. Its distributions under HD and CURN overlap substantially. A threshold set for a 5\% false-alarm probability under CURN selects 19.47\% of HD realizations (95\% Monte Carlo interval 18.13--21.16\%). This fraction estimates the detection probability, or power.

\textit{A bound for any test}---Reducing a million phases to one number could discard information about the correlations. To find out how much a better statistic could gain, we bound the power directly from the joint distribution of the phases.

We multiply the off-diagonal elements of $\Gamma_{\hd}$ by $t$, keeping each pulsar's spectrum fixed. For any chosen test, let $q_t$ be the probability of rejecting CURN. At $t=0$ the pulsars are uncorrelated, so $q_0$ is the false-alarm probability. At $t=1$ they follow the HD pattern, so $q_1$ is the power.

The Fisher information $\mathcal I(t)$ in the photon phases measures how rapidly their joint distribution changes along this path. Differentiating $q_t$ and applying the Cauchy--Schwarz inequality gives $|\dot q_t|\leq\sqrt{q_t(1-q_t)\mathcal I(t)}$~\cite{Ito}. Integrating from CURN to HD, we obtain
\begin{equation}
 2\arcsin\sqrt{q_1}\ \leq\
 2\arcsin\sqrt{\alpha}+\sqrt K ,
 \label{eq:binary}
\end{equation}
where $q_0\leq\alpha$ and $K$ bounds $\int_0^1\mathcal I(t)\,\dd t$. The same $K$ applies to every test.

\begin{figure*}[t]
\centering\includegraphics[width=.98\textwidth]{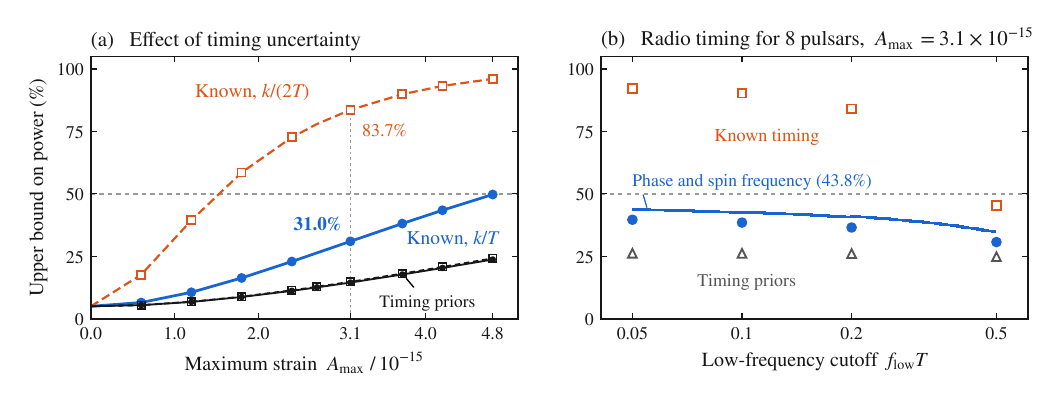}
\caption{\label{fig:spatial}How the assumed timing model and lowest frequency affect the upper bound on detection probability. All bounds apply for $A\leq A_{\max}$ at 5\% false-alarm probability. (a) At fixed span $T$, blue circles and orange squares assume known timing and periods up to $T$ and $2T$, respectively. Black curves bound mean power on the same grids with Gaussian timing priors. (b) We subtract a radio spin fit from eight pulsars and test only the corrected photon phases. For the other 16, squares assume known timing, circles allow phase and frequency offsets, and triangles use the priors in (a). The blue steps bound worst-case power for every cutoff in each interval.}
\end{figure*}

First consider Gaussian timing errors with the local precision of the photon phases. In coordinates where the CURN covariance is the identity, let $1+\lambda_j$ be the eigenvalues of the HD covariance. For smooth, positive periodic phase densities, integration by parts gives~\cite{Price,SM}
\begin{equation*}
 K=\frac12\sum_j\frac{\lambda_j^2}{1+\lambda_j}+K_{\rm prof}.
\end{equation*}
The sum is the integrated Gaussian information. The correction $K_{\rm prof}$ accounts for pulse-profile curvature, so the bound applies to the original periodic likelihood. At $a=3.1$ the two terms are 0.527860 and $6.06\times10^{-5}$.

At $\alpha=0.05$, Eq.~(\ref{eq:binary}) gives an upper bound of 30.85\% [Fig.~\ref{fig:power}(b)]. An optimal test must perform at least as well as the quadratic test. Its power therefore lies between 18.13\% and 30.85\% at 95\% Monte Carlo confidence. Only the lower endpoint has simulation uncertainty. Even an exact likelihood-ratio test could gain at most 12.72 percentage points. At the radio median $a=2.4$, the upper bound falls to 22.83\%~\cite{SM}.

\textit{Pulsar pairs}---Sharp pulse profiles make small delays easier to measure. For a constant delay in pulsar $p$ the Fisher information is $\nu_p^2\sum_{i\in p}J_i$, with $J_i=\int_0^1 [p'_i(x)]^2/p_i(x)\,\dd x$. We use conservative upper estimates of $J_i$ in the bound~\cite{SM}. With just 19.6\% of the photons, J0614$-$3329 and J1231$-$1411 supply 54\% of this information before fitting.

For an angular correlation we need both pulsars to resolve the same fluctuations. Let $F_p$ map the sine and cosine coefficients of pulsar $p$ to phase shifts at its photon times, including the rms amplitude of each mode at $a=1$. Then $W_p=F_p^\top\mathrm{diag}_{i\in p}(J_i)F_p$ measures sensitivity to those modes. Expanding about $a=0$ for known timing gives
\begin{equation}
 K=a^4\sum_{p<q}\Gamma_{pq}^2\,\mathrm{tr}(W_pW_q)+O(a^6).
 \label{eq:pairs}
\end{equation}
The trace measures how much the two pulsars overlap in frequency sensitivity. Each pair is also weighted by its squared angular correlation, as in optimal cross-correlation searches~\cite{Pairs}. Of 276 pairs, the 45 containing J0614$-$3329 or J1231$-$1411 contribute 79\% of this sum. The pair formed by these two alone contributes 18\%~\cite{SM}.

The leading term neglects the contribution of the background to the variance of each pulsar. In a mode of $W_p$ with eigenvalue $w$, the ratio of signal to measurement variance is $a^2w$. At $a=3.1$ this ratio exceeds unity for eight modes and reaches 4.04. The leading term in Eq.~(\ref{eq:pairs}) then gives 3.55, compared with 0.528 for the full expression. We use the expansion only to rank pairs in the weak-signal limit.

\textit{Uncertainty in pulsar spin}---Over a finite observing span, a slow gravitational wave can look like a change in pulse phase, spin frequency, or spin-down~\cite{Drift,PTABlox}. We allow each pulsar an unknown quadratic timing residual that stays within $\pm100\,\mu{\rm s}$ throughout the observations. This range limits the accumulated phase error to 0.063 cycles. Single-epoch uncertainties describe a different effect. Their medians range from 2.9 to 34.4$\,\mu{\rm s}$ across the sample~\cite{SM}.

We now require the false-alarm probability to stay at or below 5\% for every allowed spin history. At $a=3.1$, with all other nongravitational delays known, no test can guarantee more than 15.50\% power for the least favorable history~\cite{SM}. With known spins the quadratic test achieves at least 18.13\% at 95\% Monte Carlo confidence. Knowing the spins therefore raises the power that an optimal test can guarantee by at least 2.6 percentage points. The gap persists for $\pm90\,\mu{\rm s}$. It need not apply to an individual spin history.

\begin{figure*}[t]
\centering\includegraphics[width=.975\textwidth]{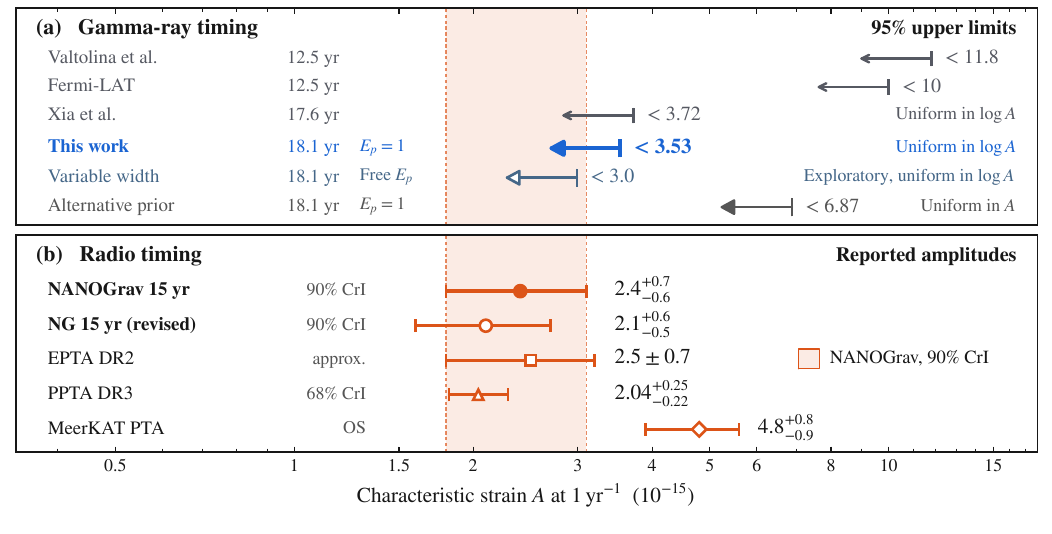}
\caption{\label{fig:main}Characteristic strain at $1\,\Myr$ for $h_c\propto f^{-2/3}$. (a) Gamma-ray upper limits~\cite{LAT,Val,Xia}. The solid blue arrow marks our 95\% credible limit. The next two rows use the same photons. We vary the likelihood width (open arrow, exploratory) or change the strain prior (gray arrow). (b) Radio measurements~\cite{NG,EPTA,PPTA,Meer,CNM}. The band marks the original NANOGrav 90\% credible interval. The two circles use the same data with different chromatic noise models. The EPTA entry summarizes DR2full and DR2new~\cite{EPTA}. Parkes reports a common-spectrum amplitude and MeerKAT an optimal statistic (OS).}
\end{figure*}

\textit{Waves longer than the data span}---Figure~\ref{fig:spatial}(a) gives a single bound valid at every amplitude up to $A_{\max}$. With known timing and the original frequency grid it is 31.0\% for $a\leq3.1$, slightly above the 30.85\% bound at $a=3.1$ alone. For the revised radio range $a\leq2.7$ it is 26.4\%. If we require a false-alarm probability of $10^{-3}$, the bound for the full range $a\leq3.1$ falls to 14.93\%~\cite{SM}.

A wave with a period longer than the observing span can produce a measurable drift~\cite{Drift}. We keep the same 18.1 yr of photons and extend the longest period from $T$ to $2T$, using 24 frequencies $k/(2T)$. The highest frequency stays fixed. Halving the lowest frequency increases its spectral density by $2^{13/3}$, but also halves the frequency spacing. The variance per quadrature thus grows by $2^{10/3}$. At 5\% false-alarm probability and with known timing, the bound rises from 31.0\% to 83.7\%. This looser bound leaves the achievable power uncertain.

The extra signal is particularly sensitive to a spin fit. A quadratic absorbs the first three terms in the Taylor expansion of a slow wave~\cite{VH,Allen}. Allowing $\pm100\,\mu{\rm s}$ of spin uncertainty reduces the bounds on guaranteed power to 15.5\% and 23.2\% on the two grids. With Gaussian priors of rms 1 ms per normalized timing parameter, both grids give a bound near 15\% on the \emph{mean} power~\cite{SM}.

For continuous spectra we retain the power law above $fT=0.5$, allow arbitrary suppression down to $fT=0.05$, and set the power to zero below it. For $a\leq3.1$ and the same priors, mean power stays below 17.76\%~\cite{SM}.

\textit{A spin fit from radio data}---Radio measurements can constrain the pulsar spin more precisely, but the same gravitational wave shifts both radio and gamma-ray pulses. Subtracting a spin model inferred from the radio data can therefore remove part of the signal in the gamma rays.

For eight pulsars with at least three years of overlapping radio observations~\cite{Timing,NGdata}, we fit a quadratic to the radio delays and subtract it at the photon times. If $P_p$ fits the coefficients and $Z_{\gamma,p}$ evaluates the polynomial, the remaining signal is
\begin{equation}
 F_{\gamma,p}^{\,\prime}=F_{\gamma,p}-Z_{\gamma,p}P_p F_{R,p},
\end{equation}
where $F_{R,p}$ and $F_{\gamma,p}$ sample the same waveform. At $a=3.1$ the rms signal absorbed by the quadratic coefficient exceeds its formal radio error for six of the eight pulsars at $f_{\rm low}=0.5/T$ and seven at $0.05/T$~\cite{SM}.

Figure~\ref{fig:spatial}(b) uses only the corrected phases. With phase and spin frequency unknown for the other 16 pulsars, guaranteed power is at most 43.8\% for $0.05\leq f_{\rm low}T\leq0.5$ and $a\leq3.1$. This bound does not constrain a joint analysis that retains the radio measurements.

\textit{The observed photon phases}---We now fit the timing parameters, keeping the noise hyperparameters fixed at preliminary estimates. On the original grid we compare an HD template at $a=4$ with $A=0$~\cite{SM}. The statistic is 4.43, below the 5\% threshold of 5.15 ($p=0.1345$). For HD against CURN the $p$ values are 0.442 at $a=2.4$ and 0.659 at $a=4.8$. These tests show no significant correlations at either fixed amplitude.

Of 1000 HD simulations at $a=2.4$, 20.6\% reject zero background but only 7.3\% reject CURN. At twice this strain the fractions are 60.4\% and 14.8\%, respectively. Each test allows 5\% false alarms~\cite{SM}.

The individual pulsars still constrain the strain [Fig.~\ref{fig:main}]. Assuming HD correlations, we use Eq.~(\ref{eq:product}) with the same strain prior as Xia \etal{}~\cite{Xia}, uniform in $\log_{10}A$ from $-20$ to $-10$. The 95\% credible upper limit is
\begin{equation}
 A_{95}=3.53\times10^{-15}\quad\text{at }1\,\Myr .
 \label{eq:result}
\end{equation}
The posterior density per decade is nearly flat at small $A$, so the lower end of the prior matters. Raising it to $10^{-19}$ gives $A_{95}=3.83\times10^{-15}$. A prior uniform in $A$ gives $6.87\times10^{-15}$.

In simulations at $a=3.56$ and 3.72, the limit covered the input in 33 and 32 of 64 trials, respectively~\cite{SM}. These simulations used timing shifts of rms $0.32\,\mu{\rm s}$ per normalized parameter, compared with 1 ms in the fit. These fractions measure coverage under that injection model. The 95\% in Eq.~(\ref{eq:result}) is a posterior probability.

As a sensitivity check, we let a factor $E_p$ per pulsar rescale the width of each epoch's phase likelihood. Near a narrow Gaussian peak this rescales an arrival-time error~\cite{Lentati,SM}. With the original strain prior the 95th percentile shifts to $3.0\times10^{-15}$. The fit to the observed photons passed the convergence tests. None of the 16 blind injection fits passed all of them, so coverage remains unknown. All angular tests and bounds use $E_p=1$.

\textit{Conclusions}---For these 24 pulsars even an ideal search would miss the HD pattern in more than two out of three trials at the upper end of the original NANOGrav interval. This result assumes $h_c\propto f^{-2/3}$ on the first 12 harmonics and a 5\% false-alarm probability. For waves longer than the observing span the answer depends strongly on how well we know the pulsars' spins.

Equation~(\ref{eq:pairs}) points to where additional observations can help. In the weak-signal regime, improving the timing of one pulsar is especially valuable when another precise pulsar probes the same frequencies. Joint radio and gamma-ray timing already improves pulsar ephemerides~\cite{Burgay}. Retaining both data sets could preserve information lost in a separate spin fit. Our photon-only bounds leave that possibility open.

\textit{Computational methods}---The sampling and simulations are detailed in Ref.~\cite{SM}. We used an artificial intelligence system developed for scientific discovery to help derive and interpret the bounds on detection probability, write analysis code, and draft and polish the manuscript.

\begin{acknowledgments}
This work was supported by the National SKA Program of China (Grant Nos.~2025SKA0110103 and 2025SKA0140100) and by the National Natural Science Foundation of China (NSFC) under Grant Nos.~12375108, 12375059, and U1931111.
\end{acknowledgments}

\textit{Data availability}---The LAT observations, the LAT pulsar timing release, and the NANOGrav 15 yr data set are publicly available~\cite{LATdata,LATrelease,NGdata}.
\makeatletter
\let\auto@bib@innerbib\@empty
\makeatother


\begin{thebibliography}{99}
\bibitem{HD} R. W. Hellings and G. S. Downs, Upper limits on the isotropic gravitational radiation background from pulsar timing analysis, \href{https://doi.org/10.1086/183954}{Astrophys. J. Lett. \textbf{265}, L39 (1983)}.
\bibitem{NG} G. Agazie \textit{et al.} (NANOGrav Collaboration), The NANOGrav 15 yr Data Set: Evidence for a Gravitational-wave Background, \href{https://doi.org/10.3847/2041-8213/acdac6}{Astrophys. J. Lett. \textbf{951}, L8 (2023)}.
\bibitem{EPTA} EPTA and InPTA Collaborations, The second data release from the European Pulsar Timing Array. III. Search for gravitational wave signals, \href{https://doi.org/10.1051/0004-6361/202346844}{Astron. Astrophys. \textbf{678}, A50 (2023)}.
\bibitem{PPTA} D. J. Reardon \etal{}, Search for an Isotropic Gravitational-wave Background with the Parkes Pulsar Timing Array, \href{https://doi.org/10.3847/2041-8213/acdd02}{Astrophys. J. Lett. \textbf{951}, L6 (2023)}.
\bibitem{Meer} M. T. Miles \textit{et al.}, The MeerKAT Pulsar Timing Array: the first search for gravitational waves with the MeerKAT radio telescope, \href{https://doi.org/10.1093/mnras/stae2571}{Mon. Not. R. Astron. Soc. \textbf{536}, 1489 (2025)}.
\bibitem{CPTA} H. Xu \textit{et al.}, Searching for the Nano-Hertz Stochastic Gravitational Wave Background with the Chinese Pulsar Timing Array Data Release I, \href{https://doi.org/10.1088/1674-4527/acdfa5}{Res. Astron. Astrophys. \textbf{23}, 075024 (2023)}.
\bibitem{LAT} Fermi-LAT Collaboration, A gamma-ray pulsar timing array constrains the nanohertz gravitational wave background, \href{https://doi.org/10.1126/science.abm3231}{Science \textbf{376}, 521 (2022)}.
\bibitem{Val} S. Valtolina, C. J. Clark, R. van Haasteren, A. Chalumeau, H. T. Cromartie, M. Kerr, L. Nieder, and A. Parthasarathy, Updated constraint for the gravitational wave background from the gamma-ray Pulsar Timing Array, \href{https://doi.org/10.1103/rrz1-mdkg}{Phys. Rev. D \textbf{113}, 063061 (2026)}.
\bibitem{Xia} Z.-Q. Xia, X. Huang, Q. Yuan, and Y.-Z. Fan, Tight bound on nanohertz Gravitational-Wave Background with 17.6 years of \textit{Fermi}-LAT data, \href{https://arxiv.org/abs/2611.35404}{arXiv:2611.35404} (2026), Tables S5 and S6.
\bibitem{AR} B. Allen and J. D. Romano, Optimal Reconstruction of the Hellings and Downs Correlation, \href{https://doi.org/10.1103/PhysRevLett.134.031401}{Phys. Rev. Lett. \textbf{134}, 031401 (2025)}.
\bibitem{SM} See Supplemental Material appended to this Letter for the data selection, likelihood, simulations, and derivation of the bounds, including Refs.~\cite{J1231,NRT,TCB,Hazboun}.
\bibitem{Catalog} D. A. Smith \textit{et al.} (Fermi-LAT Collaboration),
The Third \textit{Fermi} Large Area Telescope Catalog of Gamma-Ray Pulsars, \href{https://doi.org/10.3847/1538-4357/acee67}{Astrophys. J. \textbf{958}, 191 (2023)}, Table 4 and
\href{https://fermi.gsfc.nasa.gov/ssc/data/access/lat/3rd_PSR_catalog/}{online timing models}.
\bibitem{LATdata} Fermi Science Support Center,
\href{https://fermi.gsfc.nasa.gov/ssc/data/}{LAT photon and spacecraft data} and
\href{https://heasarc.gsfc.nasa.gov/W3Browse/fermi/fermilpsc.html}{4FGL-DR4 catalog}.
\bibitem{LATrelease} M. Kerr and A. Parthasarathy,
\href{https://doi.org/10.5281/zenodo.6374291}{Software and data release for Fermi Pulsar Timing Array}, v2, Zenodo (2022).
\bibitem{Kerr} M. Kerr \textit{et al.}, Discovery and Timing of Four $\gamma$-Ray Millisecond Pulsars, \href{https://doi.org/10.3847/1538-4357/adc7a6}{Astrophys. J. \textbf{984}, 180 (2025)}.
\bibitem{Clark} C. J. Clark, S. Valtolina, L. Nieder, and R. van Haasteren, Timing gamma-ray pulsars using Gibbs sampling, \href{https://doi.org/10.1051/0004-6361/202658946}{Astron. Astrophys. \textbf{709}, A215 (2026)}.
\bibitem{PINT} J. Luo \textit{et al.}, PINT: A Modern Software Package for Pulsar Timing, \href{https://doi.org/10.3847/1538-4357/abe62f}{Astrophys. J. \textbf{911}, 45 (2021)}.
\bibitem{DE440} R. S. Park, W. M. Folkner, J. G. Williams, and D. H. Boggs, The JPL Planetary and Lunar Ephemerides DE440 and DE441, \href{https://doi.org/10.3847/1538-3881/abd414}{Astron. J. \textbf{161}, 105 (2021)}.
\bibitem{BE} M. Vallisneri \textit{et al.}, Modeling the Uncertainties of Solar System Ephemerides for Robust Gravitational-wave Searches with Pulsar-timing Arrays, \href{https://doi.org/10.3847/1538-4357/ab7b67}{Astrophys. J. \textbf{893}, 112 (2020)}.
\bibitem{CNM} N. Agarwal \etal{}, The NANOGrav 15 yr Data Set: Impacts of Customized Chromatic Noise Models on Gravitational Wave Analyses, \href{https://arxiv.org/abs/2606.28554}{arXiv:2606.28554} (2026), Sec.~3.1.2.
\bibitem{Romano} J. D. Romano, J. S. Hazboun, X. Siemens, and A. M. Archibald, Common-spectrum process versus cross-correlation for gravitational-wave searches using pulsar timing arrays, \href{https://doi.org/10.1103/PhysRevD.103.063027}{Phys. Rev. D \textbf{103}, 063027 (2021)}.
\bibitem{Robust} R. van Haasteren, B. Allen, and J. D. Romano,
Optimal robust detection statistics for pulsar timing arrays, \href{https://arxiv.org/abs/2509.06489}{arXiv:2509.06489} (2025).
\bibitem{Summary} G. Sato-Polito, M. Zaldarriaga, and B. Zackay,
Summary statistic for pulsar timing arrays, \href{https://arxiv.org/abs/2608.05295}{arXiv:2608.05295} (2026).
\bibitem{Scores} B. Allen, J. D. E. Creighton, \'E. \'E. Flanagan, and J. D. Romano, Robust statistics for deterministic and stochastic gravitational waves in non-Gaussian noise: Frequentist analyses, \href{https://doi.org/10.1103/PhysRevD.65.122002}{Phys. Rev. D \textbf{65}, 122002 (2002)}.
\bibitem{Ito} S. Ito and A. Dechant, Stochastic Time Evolution, Information Geometry, and the Cram\'er-Rao Bound, \href{https://doi.org/10.1103/PhysRevX.10.021056}{Phys. Rev. X \textbf{10}, 021056 (2020)}.
\bibitem{Price} F. Voigtlaender, A General Version of Price's Theorem: A Tool for Bounding the Expectation of Nonlinear Functions of Gaussian Random Vectors, \href{https://doi.org/10.1007/s10959-020-01017-w}{J. Theor. Probab. \textbf{34}, 1474 (2021)}.
\bibitem{Pairs} S. J. Chamberlin, J. D. E. Creighton, X. Siemens, P. Demorest, J. Ellis, L. R. Price, and J. D. Romano, Time-domain implementation of the optimal cross-correlation statistic for stochastic gravitational-wave background searches in pulsar timing data, \href{https://doi.org/10.1103/PhysRevD.91.044048}{Phys. Rev. D \textbf{91}, 044048 (2015)}.
\bibitem{Drift} W. DeRocco and J. A. Dror, Using Pulsar Parameter Drifts to Detect Subnanohertz Gravitational Waves, \href{https://doi.org/10.1103/PhysRevLett.132.101403}{Phys. Rev. Lett. \textbf{132}, 101403 (2024)}.
\bibitem{PTABlox} G. M. Shaifullah, PTABlox: joint Bayesian inference of pulsar timing and noise parameters using a delayed acceptance architecture, \href{https://arxiv.org/abs/2612.39174v1}{arXiv:2612.39174v1} (2026), Sec.~6.1.
\bibitem{VH} R. van Haasteren and Y. Levin,
Understanding and analysing time-correlated stochastic signals in pulsar timing, \href{https://doi.org/10.1093/mnras/sts097}{Mon. Not. R. Astron. Soc. \textbf{428}, 1147 (2013)}.
\bibitem{Allen} B. Allen, A. L. von Blanckenburg, and K. D. Olum,
Pulsar timing array analysis in a Legendre polynomial basis, \href{https://doi.org/10.1103/2dft-4rjj}{Phys. Rev. D \textbf{113}, 102001 (2026)}.
\bibitem{Timing} G. Agazie \textit{et al.} (NANOGrav Collaboration), The NANOGrav 15 yr Data Set: Observations and Timing of 68 Millisecond Pulsars, \href{https://doi.org/10.3847/2041-8213/acda9a}{Astrophys. J. Lett. \textbf{951}, L9 (2023)}.
\bibitem{NGdata} NANOGrav Collaboration,
\href{https://doi.org/10.5281/zenodo.16051178}{The NANOGrav 15-Year Data Set}, v2.1.0, Zenodo (2025).
\bibitem{Lentati} L. Lentati \etal{}, European Pulsar Timing Array limits on an isotropic stochastic gravitational-wave background, \href{https://doi.org/10.1093/mnras/stv1538}{Mon. Not. R. Astron. Soc. \textbf{453}, 2576 (2015)}.
\bibitem{Burgay} M. Burgay \textit{et al.}, Radio and gamma-ray timing of TRAPUM $L$-band \textit{Fermi} pulsar survey discoveries, \href{https://doi.org/10.1051/0004-6361/202451530}{Astron. Astrophys. \textbf{691}, A315 (2024)}.
\bibitem{J1231} H. T. Cromartie, M. Kerr, S. M. Ransom, P. S. Ray, L. Guillemot, I. Cognard, E. Fonseca, and G. Theureau, Shapiro Delay Measurements from Fifteen Years of PSR J1231$-$1411 Radio Observations, \href{https://doi.org/10.3847/1538-4357/ae3d95}{Astrophys. J. \textbf{999}, 115 (2026)}.
\bibitem{NRT} For the Nan\c{c}ay timing program, see L. Guillemot \textit{et al.},
Discovery of the millisecond pulsar PSR J2043+1711 in a Fermi source with the Nan\c{c}ay Radio Telescope, \href{https://doi.org/10.1111/j.1365-2966.2012.20694.x}{Mon. Not. R. Astron. Soc. \textbf{422}, 1294 (2012)}, and I. Cognard \textit{et al.},
Discovery of two millisecond pulsars in \textit{Fermi} sources with the Nan\c{c}ay Radio Telescope, \href{https://doi.org/10.1088/0004-637X/732/1/47}{Astrophys. J. \textbf{732}, 47 (2011)}.
\bibitem{TCB} International Astronomical Union,
\href{https://www.iau.org/static/resolutions/IAU2006_Resol3.pdf}{Resolution B3 on the redefinition of barycentric dynamical time, 2006}.
\bibitem{Hazboun} J. S. Hazboun, J. Simon, X. Siemens, and J. D. Romano, Model Dependence of Bayesian Gravitational-wave Background Statistics for Pulsar Timing Arrays, \href{https://doi.org/10.3847/2041-8213/abca92}{Astrophys. J. Lett. \textbf{905}, L6 (2020)}.
\end{thebibliography}
\end{document}


\renewcommand{\theequation}{S\arabic{equation}}
\renewcommand{\thefigure}{S\arabic{figure}}
\renewcommand{\thetable}{S\arabic{table}}
\title{Supplemental Material for Limits on Detecting Hellings--Downs Correlations with Gamma-Ray Pulsars}
\author{Jianli Zhang}
\email[Contact author: ]{jlzhang@bao.ac.cn}
\author{Yunlong Zhang}
\email[Contact author: ]{zhangyunlong@bao.ac.cn}
\author{Ran Duan}
\email[Contact author: ]{duanran@bao.ac.cn}
\affiliation{National Astronomical Observatories, Chinese Academy of Sciences, Beijing 100101, People's Republic of China}
\maketitle
\setcounter{secnumdepth}{1}
\renewcommand{\thesection}{\Roman{section}}
\begin{table*}[t]
\caption{LAT sample and timing precision. We give the first and last barycentric MJD, photon count $N$, total weight, epoch count $n$, linear timing dimension $d$, spin frequency and median single-epoch delay error $\sigma_{\rm ep}$. The last three pulsars extend the reference sample.}
\label{tab:sample}
\begin{ruledtabular}
\begin{tabular}{lrrrrrrrr}
Pulsar & Start & End & $N$ & $\sum_i w_i$ & $n$ & $d$ & $\nu_{\rm spin}$ (Hz) & $\sigma_{\rm ep}$ ($\mu$s) \\
\hline
J0030$+$0451 & 54766.2 & 61380.0 & 73833 & 20741 & 55 & 3 & 205.53 & 5.14 \\
J0034$-$0534 & 54766.2 & 61353.6 & 36422 & 6609 & 54 & 3 & 532.71 & 17.69 \\
J0101$-$6422 & 54767.0 & 61379.7 & 26174 & 5367 & 55 & 12 & 388.63 & 15.84 \\
J0102$+$4839 & 54766.1 & 61353.8 & 29012 & 4595 & 54 & 3 & 337.37 & 22.42 \\
J0340$+$4130 & 54766.6 & 61353.2 & 16049 & 3634 & 54 & 3 & 303.09 & 22.63 \\
J0418$+$6635 & 54766.5 & 61204.3 & 16181 & 2512 & 53 & 7 & 343.62 & 34.45 \\
J0613$-$0200 & 54766.3 & 61379.9 & 63176 & 10589 & 55 & 3 & 326.60 & 24.24 \\
J0614$-$3329 & 54766.0 & 61379.9 & 111775 & 35497 & 55 & 3 & 317.59 & 2.87 \\
J1124$-$3653 & 54766.2 & 61353.6 & 15138 & 2845 & 54 & 11 & 415.01 & 12.68 \\
J1231$-$1411 & 54766.1 & 61379.9 & 89916 & 28169 & 55 & 3 & 271.45 & 3.16 \\
J1514$-$4946 & 54766.2 & 61379.9 & 35596 & 7917 & 55 & 12 & 278.60 & 14.18 \\
J1536$-$4948 & 54766.1 & 61379.7 & 84542 & 17159 & 55 & 12 & 324.68 & 9.30 \\
J1614$-$2230 & 54766.2 & 61353.9 & 22242 & 5022 & 54 & 3 & 317.38 & 7.94 \\
J1625$-$0021 & 54766.1 & 61380.0 & 19081 & 4387 & 55 & 3 & 352.91 & 25.21 \\
J1858$-$2216 & 54767.0 & 61353.6 & 11172 & 2076 & 54 & 11 & 419.46 & 23.10 \\
J1902$-$5105 & 54766.2 & 61379.7 & 63858 & 9912 & 55 & 12 & 573.92 & 10.46 \\
J2017$+$0603 & 54766.6 & 61379.6 & 27558 & 6645 & 55 & 3 & 345.28 & 17.74 \\
J2034$+$3632 & 54768.7 & 61379.0 & 9409 & 1818 & 55 & 7 & 273.95 & 21.97 \\
J2043$+$1711 & 54766.3 & 61379.9 & 41563 & 8094 & 55 & 3 & 420.19 & 10.18 \\
J2241$-$5236 & 54766.3 & 61353.9 & 30962 & 7804 & 54 & 8 & 457.31 & 7.47 \\
J2302$+$4442 & 54766.0 & 61380.0 & 52351 & 11737 & 55 & 3 & 192.59 & 12.35 \\
\hline
J1630$+$3734 & 54767.4 & 61378.9 & 13226 & 1480 & 55 & 6 & 301.38 & 6.98 \\
J1959$+$2048 & 54766.0 & 61379.8 & 128658 & 6082 & 54 & 74 & 622.12 & 5.43 \\
J0646$-$5455 & 54766.5 & 61379.8 & 13160 & 825 & 55 & 8 & 398.84 & 16.29 \\
\hline
All & & & 1031054 & 211515 & 1310 & & & \\
\end{tabular}
\end{ruledtabular}
\end{table*}

Sections~I--III give the strain analysis (Fig.~3). Sections~IV and V derive the power bounds (Figs.~1 and 2). Section~VI gives the tests with fitted timing parameters.
\section{Photon sample and timing model}\label{sec:sample}

To the 21 pulsars of Xia \etal{}~\cite{Xia} we add the last three in Table~\ref{tab:sample}, checking their timing on held-out photons. We fixed the sample after exploring candidates and time windows. Our span is barycentric MJD 54766.0007544--61379.9989613 ($T=571449445.08$ s). We retain individual phases and use 122-day epochs for a shared noise term.

For each epoch we vary a common delay about the best fit at $A=0$. The half-width at $\Delta\ln\mathcal L=-1/2$ defines the timing error. Table~\ref{tab:sample} reports the medians for reference.

\textit{Selection}---For the first 21 pulsars we select Pass 8 SOURCE events of 100 MeV--100 GeV within $3^\circ$ of the source, with zenith angle below $100^\circ$ and 4FGL-DR4 weight above 0.05~\cite{LATdata}. We extend the LAT release~\cite{LAT,LATrelease} for J1630$+$3734 and J1959$+$2048 with 4FGL-DR4 weight thresholds near 0.02121 and 0.01200. J0646$-$5455 uses the solution of Kerr \etal{}~\cite{Kerr} and a 0.01 threshold. We merge short final segments where applicable. For J1630$+$3734 and J0646$-$5455 we required two or more accepted intervals with predicted phase errors below 0.10 cycle. J1959$+$2048 required a separate orbital fit.

\textit{Profiles}---We refit the 21 released LAT templates to weighted phases in the reference interval and retain them for the extended data. We update the released profile for J1630$+$3734, retain the earlier profile for J1959$+$2048, and fit wrapped Gaussians plus a uniform component for J0646$-$5455. We use periodic cubic splines on 4096 equally spaced phase points. The sky model supplies the photon weights.

\textit{Time scales}---The highest background frequency, $12/T$, advances by less than $1.1\times10^{-10}$ cycle per pulsar rotation. We therefore simulate phases at fixed photon times. We hold the selection, weights and templates fixed, including profiles estimated from the same photons. Repeating the entire search and profile estimation on each realization would define a different experiment.

\textit{Astrometry and orbits}---We use external constraints on the astrometry and binary geometry of J1231$-$1411~\cite{J1231}. For J1959$+$2048, one Nan\c{c}ay timing solution evaluated at 34 epochs through MJD 57975.96 sets the orbital prior~\cite{Catalog,NRT}. We convert the spin frequency from TCB to TDB and evaluate the orbit with PINT~\cite{PINT,TCB}.

The ascending node times of J1959$+$2048 drift from an orbit of period $33\,001.9255$~s. We model this drift by a Gaussian process with Mat\'ern covariance $\sigma_q^2(1+u)e^{-u}$, where $u=\sqrt{3}|t-t'|/\ell$, $\sigma_q=2.013$ s, and $\ell=593.34$ d. Conditioning on the radio solution with 0.6 s regularization gives a mean and covariance at 68 knots, with a weaker constraint beyond the last radio epoch. We fit a cubic spline through the knots and six additional timing parameters to the photons.

For the 9.42 yr extension we reserved 35,464 photons by event identifier and fitted the others across the full span. All 14 intervals passed the orbital checks. The largest absolute offset among the reserved data was 0.011 cycles. This tests the orbit within the data span. We then used all accepted photons. In simulations we require $H\ge12$, positive log likelihood relative to a uniform profile, absolute phase offset and predictive bound below 0.08 cycles, and a log likelihood difference above 2 between the primary and secondary peaks.

\textit{Timing offsets}---We normalize a delay derivative $m_j$ as $X_j=(10\,\mu{\rm s})m_j/{\rm rms}_{\rm ref}(m_j)$, using the unweighted rms over reference photon times. A coefficient of standard deviation 100 gives 1 ms rms per column. We retain the earlier normalization for J1231$-$1411 and the six nonorbital parameters of J1959$+$2048.

Flat priors are common for linear timing offsets~\cite{NG,EPTA,Val,Clark}. A phase prior uniform over one turn is proper. Extending it over the real line would repeat each cycle infinitely often. Mean power requires a normalized distribution. Guaranteed power on a finite spin range requires no prior.

\textit{Solar System ephemeris}---We include uncertainties in the DE440 ephemeris~\cite{DE440,BE}. In units of $10^{-11}$, the independent Gaussian perturbations to the mass ratios have standard deviations 1.54977 for Jupiter, 0.817306 for Saturn, 5.71923 for Uranus, and 7.96104 for Neptune. Uniform priors have half-widths $10^{-9}$ rad per year for a rotation rate relative to MJD 55197 and 0.05 for the six Jupiter set-III coordinates. After MJD 59214 we hold the orbital basis fixed while updating the mass and rotation terms with DE440 positions.

\begin{figure*}[t]
\centering\includegraphics[width=.88\textwidth]{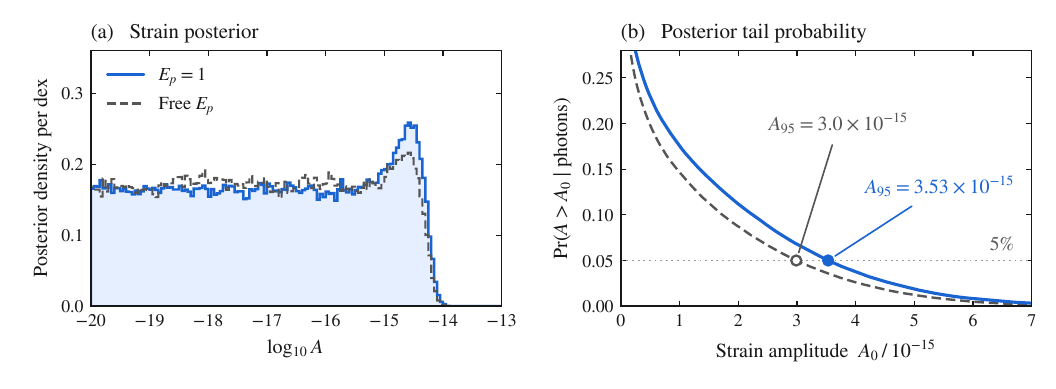}
\caption{\label{fig:post}Strain posterior for HD correlations and a log-uniform prior on $A$. The solid blue curve uses the standard phase likelihood ($E_p=1$). The dashed gray curve allows $E_p$ to vary with a uniform prior on $[0.1,5]$. (a) Density per decade of strain. (b) Posterior tail probabilities and 95th percentiles from unbinned samples.}
\end{figure*}

\section{Photon likelihood and strain posterior}

The Hellings--Downs (HD) background~\cite{HD} and each pulsar's independent red noise use $f_k=k/T$, $k=1,\ldots,12$. The intrinsic spectra replace $A$ and $13/3$ by $A_p$ and $\gamma_p$. Our independent uniform priors are $\log_{10}A_p\in[-20,-10]$, $\gamma_p\in[0,7]$, and $\log_{10}(Q_p/{\rm s})\in[-9,-5]$.

Photons from pulsar $p$ in epoch $j$ share a delay $Q_pz_j$, with $z_j$ standard normal. For other delays $X_i b$ the epoch likelihood is
\begin{equation}
 \int_{-\infty}^{\infty}\frac{e^{-z^2/2}}{\sqrt{2\pi}}
 \prod_{i\in j}p_i\big[\phi_i-\nu_p(X_i b+Q_p z)\big]\,\dd z .
\end{equation}
We use this model ($E_p=1$) for the strain limit and all correlation tests and bounds. Write $a_{95}=A_{95}/10^{-15}$.

\textit{Standard likelihood}---We correct Gaussian proposals with the photon likelihood. Both fits in Fig.~\ref{fig:post} use the same timing priors and discard 1600 of 31\,600 steps per chain. For $E_p=1$, 16 chains give $a_{95}=3.532$ (480\,000 samples, Monte Carlo range 3.43--3.64, maximum $\widehat R<1.0072$, minimum effective sample size above 964). Removing the 16.5\% posterior mass below $10^{-19}$ and renormalizing gives 3.830. A separate fit uniform in $A$ gives 6.872.

\textit{Changing the likelihood width}---We vary the width for a shared phase shift while keeping the pulse templates fixed. Each pulsar has an independent $E_p$ uniform on $[0.1,5]$~\cite{Lentati,NG,EPTA}. Write $L(u)=\prod_{i\in j}p_i(\phi_i-\nu_pX_i b-u)$ with $u=\nu_pQ_pz$. We locate a peak $c$ on a 128-point grid relative to the first residual phase, interpolate, and refine twice. For $E=E_p$ we replace $L(c+s)$ in Eq.~(S1) by
\begin{align}
 &L[c+W_E(s)]\,W'_E(s),\\
 W_E(s)&=\pi^{-1}\operatorname{atan2}(\sin\pi s,E\cos\pi s),\nonumber\\
 W'_E(s)&=E/(E^2\cos^2\pi s+\sin^2\pi s).\nonumber
\end{align}
A common rotation moves $c$ by the same amount. The map sends one cycle onto one cycle. Its Jacobian preserves the integral over the common phase at fixed phase differences. At $E=1$ we recover $L$. Near the peak $W_E(s)\simeq s/E$, so a narrow Gaussian peak of width $\sigma$ acquires width $E\sigma$. Only in this limit does $E_p$ act like a scale on arrival-time errors. The parameter $Q_p$ adds a random delay.

For a flat density about a fixed center, the Jacobian alone gives $1/E$ at the center and $E$ half a cycle away. Even for one photon with $w_i\to0$, the transformed density can depend on phase if the peak follows that photon. We therefore treat free $E_p$ as a sensitivity test.

We can preserve the uniform component $m=\min_u L(u)$ by using $m+J(L_W-m)$, where $J=W'_E(s)$ and $L_W=L[c+W_E(s)]$. The ratio to the fitted density is $1+(J^{-1}-1)m/L_W$. We bound $m$ by the minimum of $L_W$ and 16 equally spaced samples of $L$. The sum of absolute log-ratio bounds over epochs is below 0.00497 at each of the 12 observed chain endpoints. This result is local to those points.

\textit{Posterior with free $E_p$}---For J2241$-$5236, we jointly update either $E_p$ or the orbital parameters with epoch shifts. Twelve chains give $a_{95}=2.988$ (3.0 to two significant figures) from 360\,000 samples. Resampling chains gives a 95\% Monte Carlo interval of $[2.891,3.123]$. For 108 parameters and the upper-tail indicator, the largest rank-normalized split $\widehat R$ was 1.0036 (required $<1.01$) and the minimum bulk or tail effective sample size was 856 (required $>400$).

A second run on the same data with different seeds and proposals gave $a_{95}=2.942$. Raising the prior floor to $10^{-19}$ removes 60\,009 draws (16.7\%) and gives $a_{95}=3.29$.

\begin{figure}[tb]
\centering\includegraphics[width=\columnwidth]{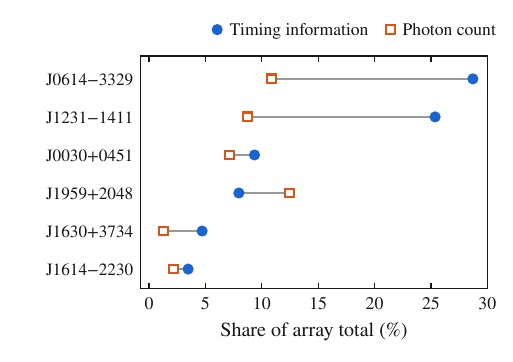}
\caption{\label{fig:response}Fraction of the total Fisher information for a constant delay before fitting (circles) and fraction of all photons (squares) for the six pulsars with the largest $w_p^{\rm time}$.}
\end{figure}

\textit{Timing information}---Let $w_p^{\rm time}=\nu_p^2\sum_{i\in p}J_i$ be the information for a constant delay. Each sine and cosine pair adds $w_p^{\rm time}S_r(f_k)/T$ to $\mathrm{tr}(W_p)$ at $a=1$. The spectral factor cancels in Fig.~\ref{fig:response}. Summing over all 276 pulsar pairs gives 0.03849 for the coefficient of $a^4$ in Eq.~(6) of the Letter. The three largest contributions to this sum come from J0614/J1231 (18.3\%), J0030/J1231 (15.4\%) and J0614/J1959 (8.8\%).

\section{Coverage at fixed strain amplitude}\label{sec:cover}
For data $D$ the posterior gives $\Pr[A\leq A_{95}(D)\mid D]=0.95$. At fixed input $A_0$, coverage is the fraction of repetitions with $A_{95}(D)\geq A_0$. It can differ from 95\%, although it averages to 95\% for parameters and data drawn from the analysis priors and likelihood. Valtolina \etal{}~\cite{Val} pooled 200 simulations with $\log_{10}A$ uniform on $[-15.5,-12.5]$ and no added timing noise. We report each input separately.

\textit{Fixed $E_p=1$}---After inspecting the data, we simulated 64 realizations at each of $a=3.56$ and 3.72, pairing nuisance parameters across amplitudes. We used weighted profiles, reference red noise and epoch delays, a shared ephemeris perturbation, and Gaussian timing shifts of width 0.032 in the normalized coordinates. We refitted the orbit of J1959$+$2048 in all 128 simulations. Each fit used four chains with the injection amplitude concealed and converged within 31\,600 steps.

The upper limit covered the input in 33/64 simulations at $a=3.56$ and 32/64 at $a=3.72$ (exact 95\% binomial intervals $[0.387,0.642]$ and $[0.372,0.628]$). At each amplitude, 71 of 896 orbital intervals failed at least one check. The same 22 realizations passed all 14 checks at both amplitudes. In this subset, the limit covered the input in 12/22 simulations at $a=3.56$ and 11/22 at $a=3.72$. Even counting all flagged realizations and all cases whose Monte Carlo interval spans the input as covered gives at most 54/64 at either amplitude.

The log-uniform prior assigns substantial probability to strains far below the LAT sensitivity. Noise priors can also affect coverage~\cite{Hazboun}. The timing shifts in these injections have a standard deviation of $0.32\,\mu{\rm s}$ per column normalized to $10\,\mu{\rm s}$, compared with 1 ms in the inference prior. These fixed-amplitude trials estimate coverage for the specified distribution of nuisance parameters. They neither sample the full inference prior nor separate the effects of the strain prior, timing distribution, and noise model.

\textit{Free $E_p$}---None of the 16 blind fits (eight each at $a=2.954$ and 3.72) met all convergence criteria. After unblinding we refitted the only realization that passed all 14 orbital checks at both amplitudes. At $a=3.72$, joint updates for J2043$+$1711 and J1959$+$2048 gave $a_{95}=6.12$. At $a=2.954$, $E_p$ and $Q_p$ for J1614$-$2230 and the ephemeris rotation rate failed to converge.

We added J1614$-$2230 to the joint updates at $a=2.954$ with the same priors. All four chains visited $E_p<0.4$. The longest stay fell from 4049 to 90 steps and the absolute correlation of $E_p$ with the ephemeris rotation rate from 0.46 to 0.10. Discarding 1200 of 31\,600 steps per chain gave $a_{95}=5.15$, maximum $\widehat R=1.0022$, and minimum effective sample size 1394. These two refits cannot establish coverage.

\section{An information bound for the angular test}\label{sec:info}
We first bound the information that the photon phases carry about the correlations. We then turn this into a limit on the power of any test. We take $E_p=1$ throughout.
With $Y$ one Julian year in seconds, the residual spectrum and first-grid quadrature variance are
\begin{align}
 S_r(f)&=\frac{A^2Y^3}{12\pi^2}(fY)^{-\gamma},&
 \rho_k&=S_r(k/T)/T .
\end{align}
We normalize $F$ at $A=10^{-15}$ and $\gamma=13/3$. In pulsar block $p$, row $i$ contains $\nu_p\sqrt{\rho_k}$ times $\sin[2\pi f_k(t_i-t_0)]$ and $\cos[2\pi f_k(t_i-t_0)]$, with $t_0$ the start of the observations. For the 24 frequencies of the second grid, $\rho_k=S_r(f_k)/(2T)$. Set $s=a^2$, $H=\Gamma_{\hd}\otimes I_{24}$~\cite{HD} ($I_{48}$ on the second grid), and $D=H-I$.

Three terms give the phases modulo one,
\begin{equation}
  y=\epsilon+N z+F b_t,\qquad
  b_t\sim{\cal N}(0,K_t),\quad K_t=s(I+tD).
  \label{eq:exp}
\end{equation}
The $\epsilon_i$ are independent phases with densities $p_i$. Timing offsets $Nz$ use an independent standard normal vector $z$. The last term changes from common uncorrelated red noise (CURN) at $t=0$ to HD at $t=1$.

We take all nongravitational delays outside $Nz$ as known. In Fig.~1, $N=0$. For the black curves in Fig.~2(a) we take columns $100\nu_p X_j$ from Table~\ref{tab:sample}, except the 68 orbital columns of J1959$+$2048. Averaging over these timing priors gives power bounds of 14.51\% and 14.81\% for $a\leq3.1$. The spin-only example below varies just three coefficients per pulsar.

\subsection{Information in the photon phases}

The first derivative measures the response to a phase shift. The second enters because $t$ changes a covariance. Numerically we use upper bounds on both integrals,
\begin{equation}
 J_i\ \geq\int_0^1\frac{p_i'^2}{p_i}\,\dd x,\qquad
 L_i\ \geq\int_0^1\frac{p_i''^2}{p_i}\,\dd x.
\end{equation}
We assume $p_i>0$, periodic and twice continuously differentiable, and omit uninformative photons so $J_i>0$. Write $J=\operatorname{diag}(J_i)$. Thus numerical overestimates of these integrals preserve the moment inequalities below. The Gaussian shifts have covariance $V=NN^\top+FK_tF^\top$ and $V'=sFDF^\top$. To transfer this derivative to the independent variables in Eq.~(\ref{eq:exp}), define
\begin{align}
 \mathcal{T}&=[J^{-1/2},\,N,\,FK_t^{1/2}], \\
 C&=\mathcal{T}\mathcal{T}^\top=J^{-1}+V,\\
 B&=\mathcal{T}^\top C^{-1}V'C^{-1}\mathcal{T} .
\end{align}
Thus $\mathcal{T}B\mathcal{T}^\top=V'$. At $s=0$ we take continuous limits for singular covariances. Both hypotheses then coincide and the power equals the actual false-alarm probability.

Write $b_t=K_t^{1/2}u$ with $u$ standard normal. Coordinate $j$ of $(\epsilon,z,u)$ has density $g_j$. Use $c_j=J_j^{-1/2}$ for photons and $c_j=1$ for normals. Both $d_j=c_jg'_j/g_j$ and $h_j=c_j^2g''_j/g_j$ have zero mean. Define
\begin{equation}
 U=\sum_{j<k} B_{jk}d_jd_k+
        \tfrac12\sum_j B_{jj}h_j .
 \label{eq:lift}
\end{equation}
For any smooth periodic function $\psi$, differentiating the Gaussian average with respect to covariance gives \cite{Price}
\begin{align}
 \partial_t {\mathrm{E}}_t\psi(y)
 &=\tfrac12\sum_{i,l}V'_{il}\,{\mathrm{E}}_t\partial_{il}\psi(y)
 ={\mathrm{E}}_t[\psi(y)U].
\end{align}
For the second equality substitute $V'=\mathcal{T}B\mathcal{T}^\top$ and integrate twice by parts. Boundary terms vanish by periodicity for the phases and Gaussian decay for $z$ and $u$. Thus the observed score is $\mathrm E_t[U\mid y]$. We need no derivative of $B$.

Conditioning on $y$ can only reduce the variance of $U$. Different unordered pairs have zero covariance since one centered independent factor occurs only once. The same argument separates pairs from diagonal terms. Using $\mathrm{E}d_j^2\leq1$, $\mathrm{E}h_j^2=2$ for normals and $\mathrm{E}h_i^2\leq L_i/J_i^2$ for photons gives
\begin{align}
 {\cal I}(t)
 &\leq {\mathrm{E}}U^2 \nonumber\\
 &\leq \tfrac12\operatorname{tr}[(C^{-1}V')^2]
    +\tfrac14\sum_{i\ {\rm photon}}\kappa_i B_{ii}^2, \label{eq:master}\\
 \kappa_i&=\max(0,L_i/J_i^2-2).
\end{align}
The trace equals $\operatorname{tr} B^2$. The first term is the information for Gaussian phase errors with variances $J_i^{-1}$. The second allows for profile curvature. If $L_i/J_i^2<2$, using the Gaussian value 2 still gives an upper bound.

\subsection{From Fisher information to detection probability}

Define $M_t=F^\top C^{-1}F$. The inverse derivative identity gives $\dot M_t=-sM_tDM_t$. Integrating the first term of Eq.~(\ref{eq:master}) therefore yields
\begin{equation}
 I_{\rm main}=\tfrac12\,\operatorname{tr}[(sD)M_0(sD)M_1].
 \label{eq:trace}
\end{equation}
Writing $C_t$ for $C$ evaluated at $t$, the nonzero eigenvalues $\lambda_j$ of $C_0^{-1/2} V'C_0^{-1/2}$ are those of $M_0^{1/2}sD M_0^{1/2}$. The Gaussian integrand is $\tfrac12\sum_j[\lambda_j/(1+t\lambda_j)]^2$. Integrating it gives the sum in the Letter. The remaining term $K_{\rm prof}$ is the second term in Eq.~(\ref{eq:fixed}) below. The curvature bound also uses only the endpoints. Each photon diagonal $B_{ii}$ is nonincreasing, since for $u_i=J_i^{-1/2}e_i$ with coordinate vector $e_i$,
\begin{equation}
 \dot B_{ii}=-2\|C^{-1/2}V'C^{-1}u_i\|^2\leq0 .
\end{equation}
It follows that $\int_0^1{\cal I}(t)\,\dd t\leq K$ with
\begin{equation}
 K=I_{\rm main}+\tfrac14\sum_i\kappa_i
      \max\{ B_{ii}(0)^2,B_{ii}(1)^2\}.
 \label{eq:fixed}
\end{equation}
For $N=0$ and $s\to0$, $M_0$ and $M_1$ tend to the block matrix with diagonal blocks $W_p$. Since $D$ has zero diagonal blocks, $B_{ii}=O(s^2)$ for photons and curvature enters at $O(a^8)$. Expanding Eq.~(\ref{eq:trace}) gives Eq.~(6) of the Letter. In a mode of $W_p$ with eigenvalue $w$, $sM_0$ has eigenvalue $sw/(1+sw)$. Replacing this by $sw$ requires $sw\ll1$. At $a=3.1$, the largest $sw$ is 4.035 and eight exceed one. We compute the full matrices for every numerical bound.

Equation~(5) of the Letter~\cite{Ito} then bounds the power of any test, even a randomized one, at size $\alpha$ by
\begin{equation}
 {\cal B}(\alpha,K)=\sin^2\!\left[\min\left(\frac{\pi}{2},
    \arcsin\sqrt{\alpha}+\frac{\sqrt K}{2}\right)\right].
 \label{eq:bound}
\end{equation}

\subsection{One bound for a range of amplitudes}

We now allow every amplitude up to a specified maximum. For the bounds in Figs.~1 and 2, $F$ and $NN^\top$ are block diagonal by pulsar. The shared ephemeris perturbations are treated as known in these bounds and fitted in the data analysis. Since $D$ has zero diagonal blocks, $B_{ii}(0)=0$ for each photon. Set $C_b=J^{-1}+NN^\top$, $Z=C_b^{-1/2}F$, $v_i=C_b^{-1/2}u_i$, $W=Z^\top Z$ and $R_s=(I+sZHZ^\top)^{-1}$. With $\eta=\|I-H^{-1}\|_2$ one obtains
\begin{align}
 |B_{ii}(1)|&=s\,|v_i^\top R_s Z D Z^\top R_s v_i|
 \nonumber\\
 &\leq\eta\,v_i^\top(R_s-R_s^2)v_i
 \leq\eta\,v_i^\top(I-R_s)v_i\equiv\eta\,\ell_i(s).
\end{align}
Here $X\preceq Y$ means that $Y-X$ is positive semidefinite, or equivalently that $v^\top Xv\leq v^\top Yv$ for every vector $v$. The first inequality follows from $-\eta H\preceq D\preceq\eta H$ because $H^{-1/2}D H^{-1/2}=I-H^{-1}$. As $s$ increases, $R_s$ decreases in this order, so each $\ell_i(s)$ is nondecreasing. Likewise, both $sM_j=Z^\top[s^{-1}I+Z(I+jD)Z^\top]^{-1}Z$, $j=0,1$, are nondecreasing in positive semidefinite order. Since $D X D$ preserves that order and the trace of the product of two positive semidefinite matrices is nonnegative, Eq.~(\ref{eq:trace}) is nondecreasing as well. For every $0\leq s\leq s_\star$ we can thus use
\begin{equation}
 K_\star=I_{\rm main}(s_\star)+
    \frac{\eta^2}{4}\sum_i\kappa_i\ell_i(s_\star)^2 .
 \label{eq:continuous}
\end{equation}
The eigenvalues of $\Gamma$ span 0.50765--3.10595, giving positive definite $I+tD$ and $\eta\simeq0.969865$. The bound holds pointwise in amplitude regardless of the shape of the test's power curve.

\subsection{Evaluation from the photon response}

For a positive cubic spline $f$ and $p_i=1-w_i+w_i f$, we divide each knot interval into four cells. On a cell of width $h$ with endpoints $l,r$, an analytic lower bound on $f$ is the minimum of its four Bernstein ordinates $f(l)$, $f(l)+hf'(l)/3$, $f(r)-hf'(r)/3$, $f(r)$. We replace $f$ in the denominator of each integral by that minimum with a $10^{-10}$ subtraction for roundoff. The smallest resulting lower bound across all 24 profiles exceeds $8.17\times10^{-5}$. We integrate the squared derivative polynomials with the exact three-node Gaussian rule. Interpolation in $w$ is conservative since $w^2/(1-w+wb)$ is convex for $b>0$. We pad these upper integrals by a multiplicative factor $1+2\times10^{-9}$. \par The calculation then uses 24 local Gram matrices of order 24. Matrix products with $C_b^{-1}$ use augmented QR factorizations. Thus we avoid forming a matrix with over a million rows and columns.

For $a=3.1$ and known timing on the first grid, curvature adds $6.06\times10^{-5}$ to the trace integral 0.527860 [Eq.~(\ref{eq:fixed})]. To cover all $a\leq3.1$ we use 0.004944 for curvature [Eq.~(\ref{eq:continuous})], giving $K_\star=0.532804$. J2241$-$5236 contributes the largest shares (18.6\% and 21.5\%). At $\alpha=0.05$, the fixed and uniform power bounds are 0.308433 and 0.309982. At $\alpha=10^{-3}$, the uniform bound is 0.149213 rounded upwards, or at most 14.93\%. Fourier moments through $48/T$ suffice for all quadratic and quartic products.
Writing $g_i=Z^\top v_i$ gives
\begin{equation}
  \ell_i=g_i^\top(s^{-1}H^{-1}+W)^{-1}g_i .
\end{equation}
In the auxiliary Gaussian model, conditioning only on pulsar $p(i)$ bounds the local posterior variance from above. With marginal prior covariance $sI$ this gives $\ell_i\leq g_{i,p}^\top(s^{-1}I+W_p)^{-1}g_{i,p}$, evaluated in the eigenbasis of $W_p$ with weights $s/(1+s\lambda_{pj})$. We use this local bound for the timing priors, second grid and finite predictor.

\textit{Average and guaranteed power}---The minimum power over a set of timing solutions cannot exceed its average under a distribution on that set. For fixed offset vector $\theta$, let $q_0(\theta)$ and $q_1(\theta)$ be size and power. If $\sup_\theta q_0(\theta)\leq\alpha$, the mean size under any Gaussian measure $\pi$ on the allowed offsets is also at most $\alpha$. Hence
\begin{equation*}
 \inf_\theta q_1(\theta)\leq\int q_1(\theta)\,\dd\pi(\theta)
 \leq {\cal B}(\alpha,K_\star[\pi]),
\end{equation*}
by Eq.~(\ref{eq:continuous}). This bounds worst-case power whenever the allowed offsets contain the support of $\pi$.

For pulsar $p$ take a spin delay $g_p(x)=\sum_{j=0}^2 c_{pj}P_j(x)$ in seconds with Legendre polynomials on the span $-1\leq x\leq1$. Varying only these three spin coefficients, with independent Gaussian priors of width $\sigma$, gives the following bounds on mean power for $a\leq3.1$.
\begin{center}
\begin{tabular}{lrrr}
\hline
$\sigma$ ($\mu$s) & 1 & 10 & 100\\
\hline
$k/T$ & 27.86\% & 15.50\% & 14.54\%\\
$k/(2T)$ & 79.20\% & 23.16\% & 14.88\%\\
\hline
\end{tabular}
\end{center}
These entries bound the average over spin coefficients. Below we use the same distribution at $\sigma=10\,\mu{\rm s}$ to bound the worst case for a bounded range of delays. After fitting a quadratic, the residual amplitude of a slow sinusoid is $O[(fT)^3]$ as $fT\to0$ and its power is $O[(fT)^6]$. The table uses finite widths and the actual photon times.

Here $\sigma$ is the rms of each of three spin coefficients. The 1 ms width in Fig.~2(a) applies to each normalized timing column, including parameters other than spin.

\subsection{Quadratic statistic for photon phases}

For Fig.~1 we set $a=3.1$ and use 12 frequencies. With all other delays known we add $Fb_t$ modulo one to independent phases from $p_i$ drawn by rejection in cubic spline cells selected by integrated envelope mass.

For phase scores $s_i=-p_i'(\phi_i)/p_i(\phi_i)$, let $h=F^\top(s_i)_i$ and let $\widetilde W$ be the block diagonal timing information used for the bound. We rank the simulated data sets by
\begin{align}
 R &= \tfrac12 h^\top (P_1-P_0) h,\\
 P_t&=(K_t^{-1}+\widetilde W)^{-1}.\nonumber
\end{align}
The exact likelihood ratio requires integration over 576 Gaussian coefficients per hypothesis. We use $R$ only for ranking. The simulated phases follow the full periodic model under both hypotheses, so calibrating the threshold does not require a Gaussian approximation.

Of 20\,000 independent HD realizations, 3894 exceed the 19\,000th of 19\,999 ordered CURN statistics, giving 19.47\% power. Binomial order statistics 18\,929 and 19\,069 bracket the population threshold. The corresponding counts, 4102 and 3750, give upper and lower exact binomial limits. Allocating 0.0125 to each of the four tails yields the 95\% interval $[0.18134,0.21158]$ rounded outwards.

Figure~1(a) uses bins of width 0.125 with an edge at the threshold. In Fig.~1(b) we count HD scores above CURN order $20\,000-j$ at nominal size $j/20\,000$, $20\leq j\leq2000$. The dashed curve uses Eq.~(\ref{eq:bound}). Counts use unbinned scores. At $a=2.4$ the trace and curvature terms are 0.297236 and $2.20\times10^{-5}$, giving 22.83\% at $\alpha=0.05$.

\begin{table}[t]
\caption{Radio-only timing fits on the LAT span. The last three columns give the formal error on the $P_2$ coefficient and the modeled rms projected into it at $a=3.1$ for two low-frequency cutoffs $b=f_{\rm low}T$. All three are in $\mu{\rm s}$.}
\label{tab:transferfit}
\begin{ruledtabular}
\begin{tabular}{lrrrr}
Pulsar & Epochs & Fit error & $b=0.5$ & $b=0.05$\\\hline
J0030$+$0451 &670&3.436&2.339&3.831\\
J0340$+$4130 &228&1.360&3.820&4.948\\
J0613$-$0200 &324&1.790&2.640&4.060\\
J1614$-$2230 &362&1.076&2.745&4.125\\
J1630$+$3734 &71&16.524&5.959&6.751\\
J2017$+$0603 &154&0.822&3.936&5.040\\
J2043$+$1711 &459&0.153&3.769&4.907\\
J2302$+$4442 &236&1.882&3.879&4.995\\
\end{tabular}
\end{ruledtabular}
\end{table}

\textit{Unknown spins in a finite range}---At $a=3.1$ on the same grid let $\Theta_B$ require $|g_p(x)|\le B=100\,\mu{\rm s}$ for all times and pulsars. For a linear drift about midspan this allows $|\Delta\nu|/\nu\leq2B/T=3.50\times10^{-13}$. The best power guaranteed throughout this set is
\begin{equation*}
 \beta_B=\sup_{\psi:\,\sup_{\Theta_B} q_0^\psi\le\alpha}
             \inf_{\Theta_B} q_1^\psi ,
\end{equation*}
where $\psi$ ranges over phase tests. To bound $\beta_B$ we introduce an auxiliary Gaussian distribution. For this distribution with $\sigma=10\,\mu{\rm s}$, $\sum_{j=0}^2P_j^2\le3$ gives $\sup_x |g_p(x)|\le1.733\,\|c_p\|_2$. Hence
\begin{equation*}
 \pi(\Theta_B^c)\le 24\,\Pr\{\chi_3>B/(1.733\sigma)\}
 <7\times10^{-6}\equiv\epsilon ,
\end{equation*}
where $\chi_3$ is the length of a standard normal triple. Thus the auxiliary distribution assigns probability at least $1-\epsilon$ to the allowed set. Mean size is at most $\alpha+(1-\alpha)\epsilon$ and mean power is at least $(1-\epsilon)\inf_{\Theta_B} q_1^\psi$. Applying Eqs.~(\ref{eq:bound}) and (\ref{eq:continuous}) to the full Gaussian with $K_\star\le0.128224$ (trace 0.1271365 and curvature 0.0010872 before rounding the sum upwards) gives, for $\alpha=0.05$,
\begin{equation*}
 \beta_B\le\frac{{\cal B}(\alpha+(1-\alpha)\epsilon,0.128224)}
                   {1-\epsilon}<0.1550 .
\end{equation*}
With known spins we can remove the delays for every $c$. The resulting gain in guaranteed power is at least $0.18134-0.1550>0.026$ at 95\% Monte Carlo confidence. It may differ for an individual spin solution.

The delay range need not be exactly $100\,\mu{\rm s}$. With $B=90\,\mu{\rm s}$ the same tail bound gives $\epsilon<1.44\times10^{-4}$ and $\beta_B<0.1552$. The difference from 0.18134 still exceeds 0.026. For $B=100\,\mu{\rm s}$ we can use the same auxiliary spin distribution on the second frequency grid. The trace contribution there is 0.304635 and the curvature allowance is 0.001175, rounded upwards. Using $K_\star\leq0.305810$ and $\epsilon=7\times10^{-6}$ gives $\beta_B<0.23157$. The uniform information bounds apply at every $0<a\leq3.1$ on the respective grids. Only the comparison with the simulated lower limit uses $a=3.1$.

\section{Low-frequency response after a radio timing fit}\label{sec:radio}

A radio spin fit removes part of the same waveform we seek in the gamma rays. To include waves with periods longer than $T$, we now use a continuous spectrum.

We write time as $x=2(t-t_0)/T-1$ and frequency as $u=fT$. For a residual spectrum proportional to $f^{-13/3}$, we set $\delta=10/3$ so that the integrand scales as $u^{-1-\delta}$. In units of the fundamental Fourier variance, the stationary kernel with lower cutoff $b=f_{\rm low}T$ is
\begin{equation}
 k_b(x,y)=\int_b^\infty u^{-1-\delta}\cos[\pi u(x-y)]\,\dd u .
\end{equation}
We include all frequencies above $b$. For $z=x-y$, we evaluate the integral as
\begin{align}
 k_b&=c_\delta|z|^\delta+\sum_{m=0}^{\infty}
 \frac{(-1)^m(\pi z)^{2m}b^{2m-\delta}}{(2m)!(\delta-2m)},\\
 c_\delta&=\pi^\delta\Gamma(-\delta)\cos(\pi\delta/2),
\end{align}
with the Euler gamma function. This follows by subtracting the first two terms of the cosine series before integration and restoring their integrals above $b$. We keep terms through $m=22$ for $b\le0.5$.

\textit{The part removed by the radio fit}---Eight pulsars have at least three years of wideband NANOGrav data within the LAT span~\cite{Timing,NGdata}. For each, we replace the radio spin columns by the three polynomials $Z(x)=(1,x,(3x^2-1)/2)$ on the LAT time axis. We denote their values at radio and photon times by $Z_R$ and $Z_\gamma$, respectively. The map $B_R$ takes an achromatic delay into the whitened radio data. Such a delay does not affect the dispersion measurements. The projector $Q$ removes the remaining whitened timing and dispersion columns. The polynomial fit is
\begin{equation}
 P=(QB_RZ_R)^+ QB_R,\qquad P Z_R=I_3 ,
\end{equation}
where $+$ denotes a pseudoinverse. Table~\ref{tab:transferfit} compares the formal error on the quadratic coefficient in a fit without a common signal to the rms signal absorbed by that coefficient.
The same gravitational wave produces delays $F_{R,p}$ at the radio epochs and $F_{\gamma,p}$ at the photon times. The radio fit absorbs the polynomial with coefficients $P_pF_{R,p}$. After subtraction at the photon times, the residual delay in seconds is
\begin{equation}
 F'_p=F_{\gamma,p}-Z_{\gamma,p}P_p F_{R,p}.
 \label{eq:response17}
\end{equation}
The bands share one pulsar term. We convert $F'_p$ to cycles with $\nu_p$ and discard the radio data and fitted coefficients. Revealing independent radio errors can only help. The bound does not apply to a joint fit that retains the radio measurements.

The other 16 LAT pulsars have no radio fit in this comparison, so their response remains $F_{\gamma,p}$. For these pulsars, Fig.~2(b) compares three cases. In the first, all nuisance delays are known. The power bound for $a\leq3.1$ rises from 45.5\% to 92.2\% as $b$ falls from 0.5 to 0.05. In the second, only phase and spin frequency are unknown, with independent Gaussian widths of 1~ms on the $P_0$ and $P_1$ coefficients. The third uses the Gaussian timing distribution of Fig.~2(a).

\textit{Bounding the continuous spectrum}---We split the random process into a part predictable from a finite set of coefficients and an independent remainder. We project the scalar process onto its first 24 Legendre coefficients in the basis $\sqrt{2j+1}P_j$, $j=0,\ldots,23$, with measure $\dd x/2$. For coefficient covariance $G$ and cross covariance $c(x)$ with the original field, the predictor has response $c(x)^\top G^{-1/2}$. Its independent remainder has kernel
\begin{equation}
 R(x,y)=k_b(x,y)-c(x)^\top G^{-1}c(y).
\end{equation}
The radio subtraction in Eq.~(\ref{eq:response17}) is linear, so we apply it separately to the predictor and its residual. For example, at photon $i$ the corrected residual is the photon residual minus a weighted sum of the radio residuals, with weights given by row $h_i$ of $Z_{\gamma,p}P_p$. If $R_{RR}$ is the residual covariance at the radio times, the triangle inequality for rms delays bounds the corrected variance by $(\sqrt{R_{ii}}+\sqrt{h_iR_{RR}h_i^\top})^2$. We add numerical allowances of $10^{-7}$ and $10^{-7}(\sum_j|Z_{ij}|\|P_{j:}\|_1)^2$ to the two variances, respectively, in normalized units.

We first introduce HD correlations in the predictor and then in the residual. These Gaussian fields are independent. Revealing the field whose correlations are held fixed at each step can only increase the information.

The change in $\arcsin\sqrt q$, where $q$ is the rejection probability, is at most half the path length $\int\sqrt{\mathcal I(t)}\,\dd t$ on each step. Thus we may add the two length bounds before applying Eq.~(\ref{eq:bound}). For the predictor, Eq.~(\ref{eq:continuous}) gives a length bound $\sqrt{K_\star}$. To bound the remaining length, let $\mathcal V_p$ be the phase autocovariance of the residual band at unit amplitude. Define $d_p=\operatorname{tr}(C_{b,p}^{-1}\mathcal V_p)$ with the noise-only block $C_{b,p}$ of $C_b$. Summing the diagonal variance bounds with weights $J_i$ gives an upper bound on $d_p$. The additional length obeys
\begin{equation}
 \mathcal L_{\rm add}\leq s\left[\sum_{p<q}\Gamma_{pq}^2 d_p d_q\right]^{1/2}.
\end{equation}
To see this, in Eq.~(\ref{eq:lift}) distribute derivatives only to noise coordinates using $\mathcal{T}_b=[J^{-1/2},N]$ in place of $\mathcal{T}$ and $C_b=\mathcal{T}_b\mathcal{T}_b^\top$. The covariance derivative has zero diagonal blocks, so the curvature term vanishes. Each squared norm of an off-diagonal whitened covariance block is bounded by the product of the two response traces times $s^2\Gamma_{pq}^2$ by Cauchy--Schwarz. \par For the uncorrected 24-pulsar array with the broad linear timing distribution of Fig.~2(a), omitting the radio subtraction and retaining the residual bound gives upper bounds of 14.88\%, 14.85\%, 14.77\% and 13.91\% at $b=0.05,0.1,0.2,0.5$, respectively ($a\leq3.1$). These are pointwise bounds.

\textit{A bound for every cutoff in an interval}---So far each bound applies at one chosen cutoff. To include the frequencies between two cutoffs, we split the spectrum again. For $l\leq b\leq h$, we first change the correlations above $h$. In the second step, we change them only in the remaining band $[b,h]$. Its covariance is bounded by that of the full cell $[l,h]$. Let $D_p(l)$ be the predictor trace at cutoff $l$ and $r_p(l)$ an upper bound on the corresponding residual trace. We use
\begin{align}
 d_p(l,h)&=D_p(l)+r_p(l)-D_p(h)+10^{-8},\\
 {\cal L}_{[l,h]}&\leq {\cal L}_{h}
 +a^2\left[\sum_{p<q}\Gamma_{pq}^2 d_p(l,h)d_q(l,h)\right]^{1/2}.
\end{align}
All traces use $C_{b,p}^{-1}$ weighting. The full trace at $l$ minus that at $h$ equals the trace of the cell. Omitting the nonnegative residual trace at $h$ can only increase this difference. Thus, the two predictors need not use the same subspace. \par For the 24 LAT pulsars before any radio subtraction, take one cell $[0.05,0.5]$ and the same Gaussian timing offsets as in Fig.~2(a). Multiplying the common residual spectrum in that cell by any $0\leq w(f)\leq1$ can only decrease its covariance in positive semidefinite order. Consequently, the trace bound applies to every such spectrum. With zero power below the cell and the original spectrum above it, the predictor above $0.5$ gives $K_\star<0.097795$. The residual and cell together add less than 0.106030 in length, giving $\mathcal B(0.05,(\sqrt{0.097795}+0.106030)^2)<0.1776$.

For the eight radio fits in Fig.~2(b), we divide $[0.05,0.1]$, $[0.1,0.2]$ and $[0.2,0.5]$ into 8, 12 and 24 cells uniform in $b^{2/3}$. Applying the uniform bound with $a_{\max}=3.1$ above each cell gives a maximum power bound of 0.437913 (first cell, rounded upward).
\section{Detection statistics and simulations}\label{sec:tests}
For Table~\ref{tab:power} we simulate 1000 HD signals at each amplitude, fixing $\log_{10}Q_p$, $\log_{10}A_p$, and $\gamma_p$ at the componentwise posterior medians of a preliminary LAT fit. We draw Gaussian Earth and pulsar terms, intrinsic red noise, epoch delays, timing offsets of width 0.032 in normalized units, and the ephemeris perturbations of Sec.~I. We shift independent phases drawn from $p_i$. Across amplitudes only the gravitational signal is rescaled. We simulate the J1959$+$2048 orbit nonlinearly and fit its linearized response.

Let $B_{a,H}$ be the largest penalized log likelihood found at amplitude $a$ and spatial covariance $H$. The penalty is half the squared norm of the standardized coefficients. We fit timing parameters, the background and intrinsic red-noise realizations, epoch delays, and ephemeris perturbations within physical bounds at fixed noise hyperparameters. We use the total red covariance for $a,H$ and the four Gaussian ephemeris perturbations in the penalty. Data-independent constants cancel in the rank calibration. Our test statistics are
\begin{align}
 U_{\rm power}&=B_{4,\hd}-B_0 ,&
 U_{\rm spatial}(a)&=B_{a,\hd}-B_{a,\curn}.
\end{align}
The first test always compares an HD template at $a=4$ to zero background. The observed value is 4.4330, giving $p=(537+1)/4000=0.1345$. The second compares models at the same $a$. Its calibration is conditional on this amplitude and the stated noise parameters. We do not maximize over amplitudes or integrate over an amplitude prior in this test. At $a=2.4$ and 4.8 the observed values are 0.0176 and $-0.352$. The upper-tail probabilities under CURN are 0.442 and 0.659. The lower-tail probabilities under HD are 0.470 and 0.190.
Each realization uses the same selection rule for two initial orbits, nine zero-background iterations and five damped Fisher scoring steps per hypothesis with the exact photon likelihood and gradient. We cap the step factor at 0.85 and the rms displacement per pulsar at 0.06 cycles.

\begin{table}[tb]
\caption{\label{tab:power}Power in percent for two tests applied to the same HD realizations with timing parameters fitted. Brackets give 95\% Monte Carlo intervals including threshold uncertainty.}
\begin{ruledtabular}
\begin{tabular}{ccc}
Injected $a$ & Reject $A=0$ & Reject CURN\\\hline
2.4 & $20.6\ [16.7,25.2]$ & $7.3\ [3.8,12.2]$\\
4.8 & $60.4\ [55.6,65.5]$ & $14.8\ [10.3,21.3]$\\
\end{tabular}
\end{ruledtabular}
\end{table}

\textit{Calibration}---For a 5\% false-alarm probability we use 3999 simulations with no background and 1999 CURN simulations per amplitude. Independent samples of 1000 each give 52, 43 and 48 false alarms, respectively. We split the error probability equally between the threshold interval from binomial order statistics and exact binomial limits on the counts at its endpoints.

\textit{Evaluation of the bounds}---For known timing on the first frequency grid, we use the full covariance to evaluate the curvature term. In all other cases we use the local variance bound.

\makeatletter
\let\auto@bib@innerbib\@empty
\makeatother